\documentclass[aip,jap,reprint,amsmath,amssymb]{revtex4-2}
\usepackage{graphicx}
\usepackage{bm}
\usepackage{booktabs}
\usepackage{hyperref}
\hypersetup{hidelinks,pdftitle={An analytical fluid model and a semi-analytical extension for EUV-induced hydrogen plasma near a photoemitting mask},pdfauthor={Yinjian Zhao and Zhe Liu}}
\newenvironment{resultformula}
  {\let\plainresultnumber\theequation
   \renewcommand{\theequation}{\plainresultnumber\protect\ensuremath{{}^{\ast}}}}
  {}
\begin{document}
\title{An analytical fluid model and a semi-analytical extension for EUV-induced hydrogen plasma near a photoemitting mask}
\author{Yinjian Zhao}
\email[Corresponding author: ]{zhaoyinjian@hit.edu.cn}
\author{Zhe Liu}
\affiliation{School of Energy Science and Engineering, Harbin Institute of Technology, Harbin~150001,~China}
\date{30 November 2026}
\begin{abstract}
In extreme-ultraviolet (EUV) lithography, the plasma formed in hydrogen exposes the mask to ion bombardment. We develop a one-dimensional model for estimating the plasma response to the first EUV pulse at a floating, photoemitting mask. An analytical fluid baseline describes ion production, conversion, and transport. A semi-analytical extension follows ion trajectories in the sheath and carries their densities and fluxes at switch-off into the afterglow. At switch-off, both the extension and a three-dimensional particle-in-cell simulation show a positive-ion density peak where $\mathrm{H}_2^+$ flows away from the mask. In the model, ions nearer the mask gain on those ahead because the outward sheath field decreases with distance. At the end of the 100-ns pulse, the normalized absolute error in total ion density within 3~mm of the mask is 5.6\% for the extension and 25.1\% for the baseline. The baseline captures bulk ion buildup, while distinguishing gas-born and mask-emitted electrons improves the illuminated electron temperature profile.
\end{abstract}
\maketitle
\section{Introduction}\label{sec:intro}

In an extreme-ultraviolet (EUV) lithography scanner, hydrogen helps keep optical surfaces clean, but each light pulse also creates a plasma that exposes the mask (reticle) to ion bombardment.\cite{kerkhof} The electrical conditions at the mask matter for its coating. In EUV beamline tests on tantalum-based reticle blanks, Stortelder \textit{et al.} observed blistering under a $-30$~V sample bias. The grounded reference remained free of detectable blisters during its exposure.\cite{stortelder} For a floating mask, the surface potential evolves during the pulse. A 13.5-nm photon absorbed in hydrogen can release a fast electron into the gas, while absorption at the mask can eject a much slower electron. Their motion helps set the electric field through which ions travel.

Studies of the reticle and its immediate surroundings show why the electrical boundary condition matters. For a floating reticle, van de Kerkhof \textit{et al.} calculated that photoemission charges the illuminated face positively during a pulse and that electrons from the plasma subsequently discharge it.\cite{reticlecharging} Their scanner calculations also showed that this transient potential reduces the peak energy of ions reaching the illuminated face relative to nearby grounded surfaces.\cite{kerkhof} An electrostatic chuck adds an applied field. Han and Fu found that its spatial distribution changes where ions accelerate,\cite{hanfield} and that the field between the reticle and a grounded masking blade enhances ion loss after switch-off.\cite{hanchuck} These local plasma conditions also affect contaminants. Three-dimensional particle-in-cell (PIC) simulations by Chaudhuri \textit{et al.} showed that the charge acquired by a nanoparticle depends on its position relative to the EUV beam and on the plasma remaining between pulses.\cite{particlecharging}

Laboratory diagnostics constrain different parts of this process. Time-resolved microwave cavity measurements in hydrogen distinguish direct photoionization from subsequent electron-impact ionization through their pressure dependence.\cite{horst} At 5~Pa, mass-resolved measurements identify the hydrogen ion species and their impact energies at an exposed surface,\cite{ven} and time-resolved measurements follow the energy distributions into the afterglow.\cite{beckersafter} A cavity measures a weighted electron density over its volume. An ion analyzer samples particles arriving at its entrance. The density and signed flux of each species at a given height above the mask therefore provide complementary tests of a transport model.

Kinetic calculations have resolved charge separation in EUV-induced plasmas,\cite{astakhov} sheath evolution at a reflective mirror,\cite{zhang} and the influence of repeated pulses on ion accumulation and conversion.\cite{liu} Calculations that distinguish electrons by their origin show that gas-born and surface-emitted electrons contribute differently to plasma production and loss.\cite{wangsources} Three-dimensional calculations in a reticle geometry also predict a transient double layer at the edge of the illuminated beam, where the field has a transverse component.\cite{chaudhuri} Outside the reticle geometry, Piskin \textit{et al.} followed gas photoelectrons and electrons emitted from surfaces in a hybrid calculation of pulsed hydrogen plasmas in an EUV source chamber.\cite{piskin} In their scanner study, van de Kerkhof \textit{et al.} also considered diffusive decay between pulses.\cite{kerkhof} In a beamline test chamber, Kemaneci \textit{et al.} used PIC during the early discharge and a fluid electron description with kinetic ions once the afterglow electrons had cooled.\cite{hybridebl} Stationary emissive-sheath theory relates the surface potential to the fraction of emitted electrons that return.\cite{campanell}

Detailed predictions near a floating mask have largely relied on computationally demanding kinetic simulations. A compact analytical description linking the illuminated sheath to the early afterglow would let engineers make preliminary estimates of the density and signed flux of each species at distance $z$ (m) from the mask and time $t$ (s) since light onset. A particular question is how a density peak can form near the mask while ions there are moving away from it. We address this question with an analytical fluid baseline for ion production, conversion, and transport and a semi-analytical extension that follows sheath-accelerated trajectories. Both carry the ion inventories and fluxes at switch-off into the afterglow. We test the predicted profiles against a three-dimensional PIC calculation with Monte Carlo collisions (PIC--MCC), and use the number of ions that reach the mask as a separate test of surface exposure.

Section~\ref{sec:pic} describes the three-dimensional PIC simulation and the sampling of profiles normal to the mask. Section~\ref{sec:models} presents the analytical and semi-analytical expressions for illumination and the afterglow and compares the predicted profiles with PIC. Section~\ref{sec:deriv} outlines how these expressions follow from the fluid balances and the assumptions used at each stage. Section~\ref{sec:conclusions} discusses what the comparison implies for modeling the plasma in the bulk and near the mask.

\section{Three-dimensional kinetic reference}\label{sec:pic}
We use a three-dimensional electrostatic PIC--MCC simulation as a kinetic reference for testing the one-dimensional theory during illumination and the afterglow. We built the simulation code using the \href{https://algoplasma.readthedocs.io/en/develop/}{AlgoPlasma} algorithm library.\cite{algoplasma} We first describe the geometry, particle sources, and boundary conditions, then explain how we extract profiles normal to the mask from the three-dimensional data.

\subsection{Geometry, sources, and boundaries}
The rectangular domain measures $20\times120\times20$ mm$^3$. The coordinates $x$, $y$, and $z$ span the short beam axis, long beam axis, and outward mask normal, respectively. Initially the volume contains neutral $\mathrm{H}_2$ at pressure $p_g=5$ Pa and gas temperature $T_g=300$ K, with zero electron and ion densities. The ideal-gas number density is $n_g=p_g/(k_B T_g)=1.207\times10^{21}\,\mathrm{m^{-3}}$. A rectangular 100-ns pulse of 13.5-nm radiation enters at $z=20$ mm and propagates toward the mask at $z=0$. Each pulse carries 1 mJ. The beam has a 10-mm Gaussian full width at half maximum in $x$ and a 110-mm illuminated width in $y$. The optical calculation includes a single reflection from the mask with reflectivity 0.65.

Gas absorption has three ionizing branches. At the photon energy $E_\gamma=hc/\lambda_\gamma=91.84$ eV for $\lambda_\gamma=13.5$ nm, the event cross sections for production of $\mathrm{H}_2^+$, $\mathrm{H}^++\mathrm H$, and two $\mathrm H^+$ are $4.846$, $1.053$, and $0.2792$, respectively, in units of $10^{-24}$ m$^2$. These inputs combine the total absorption, dissociative branching, and double-ionization measurements.\cite{samson,chung,dujardin} Their sum is the absorption cross section $\sigma_{\rm abs}=6.178\times10^{-24}\,\mathrm{m^2}$. An absorbed photon therefore produces an intact $\mathrm H_2^+$ with probability $\sigma_2/\sigma_{\rm abs}=0.7844$, where $\sigma_2$ denotes the first channel. The last branch produces two electrons per event. The PIC calculation follows electrons, $\mathrm{H}^+$, $\mathrm{H}_2^+$, $\mathrm{H}_3^+$, and neutral H in the prescribed molecular background. Electron collisions include elastic scattering, excitation, ionization, and dissociation.\cite{yoon} The ion network includes charge transfer and $\mathrm{H}_2^++\mathrm H_2\rightarrow\mathrm H_3^++\mathrm H$. Momentum-transfer data specify $\mathrm{H}_3^+$ and H transport in $\mathrm{H}_2$.\cite{phelps} Volume recombination is disabled in this run.

\begin{figure}[tb]
\centering
\includegraphics[width=.98\columnwidth]{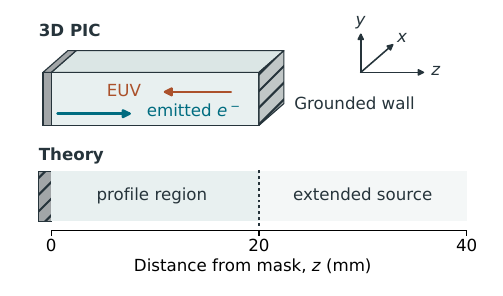}
\caption{\label{fig:normal-geometry}Three-dimensional PIC domain and one-dimensional theory on a common mask-normal $z$ scale. The box spans 20~mm along $x$ and 120~mm along $y$ in the mask plane (transverse lengths drawn schematically). EUV light travels toward the floating mask at $z=0$, and emitted electrons initially move into the gas. The grounded wall closes the PIC box at $z=20$~mm. In the theory the dashed line at the same height marks the end of the profile comparison. Ions born in the extended source can cross this line.}
\end{figure}

The initially uncharged floating conductor spans $17.5\times117.5$ mm$^2$, leaving a 1.25-mm gap to each lateral wall. Direct EUV photoemission from illuminated metal has an assumed yield of 0.02 electron per incident photon and a Maxwellian emission temperature of 3 eV.\cite{kerkhof} Electron impact at the metal also permits reflection and secondary emission, using a Ru total-yield curve and a decomposition into elastic, rediffused, and true-secondary contributions.\cite{iida,furman} The perimeter gap permits particle escape and imposes a homogeneous Neumann boundary on the electrostatic potential. The surrounding solid walls, including the upper face at $z=20$ mm, are grounded. Ions reaching a solid surface are neutralized. Electrons interact with the surface according to its impact-yield model. Incident neutral H has a probability of 0.1 of removal by surface recombination, with the surviving fraction diffusely re-emitted at 300 K. The upper wall therefore affects both the charge balance and potential profile. Figure~\ref{fig:normal-geometry} shows how the same height enters the theory. Particles can cross $z=20$ mm there, and the gas photoionization source extends to 40 mm.

\subsection{Discretization and diagnostics}
The field mesh has $96\times384\times64$ cells with uniform transverse spacings $\Delta x=0.2083$ mm and $\Delta y=0.3125$ mm. The spacing along $z$ increases from 0.0811 mm beside the mask to 0.8333 mm at the upper wall. The particle and electrostatic field updates use variational cloud-in-cell coupling and an adaptive time step. The first light pulse takes 17\,892 steps, giving a mean step of 5.59 ps. The production trajectory covers five 20-$\mu$s periods, or $100~\mu$s, in 1\,744\,053 steps. Two compute nodes ran 64 MPI ranks with 12 OpenMP threads per rank. The advancing job segments took 28.17 h in total, including communication, diagnostics, and checkpoint I/O. The final population was approximately $1.01\times10^8$ macroparticles. All theory comparisons below use the first period, which starts in un-ionized gas.

\begin{figure*}[t]
\centering
\includegraphics[width=.96\textwidth]{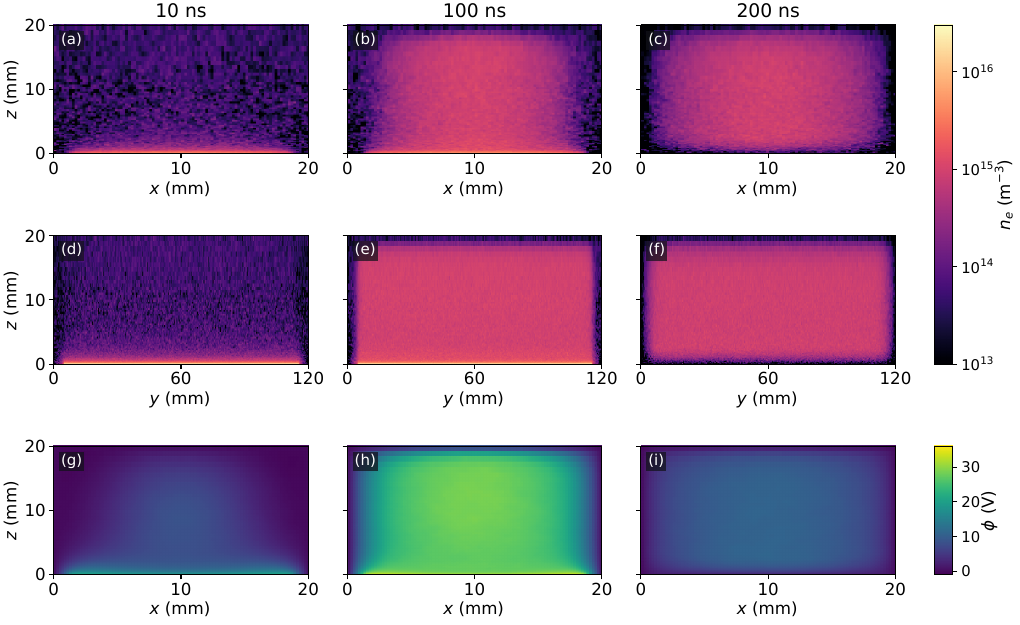}
\caption{\label{fig:pic-orthogonal}First-pulse PIC snapshots at 10, 100, and 200 ns, measured from light onset. (a)--(c) Electron density in the central $x$--$z$ plane. (d)--(f) Electron density in the central $y$--$z$ plane. (g)--(i) Potential relative to ground (V) in the same $x$--$z$ plane as (a)--(c). Each plane averages the two cell layers bracketing $y=60$ mm or $x=10$ mm. The density panels share one logarithmic color scale, with values below $10^{13}$ m$^{-3}$ drawn at the scale floor. The vertical coordinate starts at the mask. The horizontal axes span different physical lengths in the two orientations.}
\end{figure*}

At 10 ns a thin electron-rich layer extends along the illuminated metal while most of the gas remains weakly ionized [Fig.~\ref{fig:pic-orthogonal}(a),(d)]. By 100 ns the gas interior has filled in and the near-wall electron peak persists. At 200 ns, 100 ns after switch-off, the bright layer has disappeared. The peak cell-centered potential in the central $x$--$z$ slice changes from 24 V to 36 V and then to 11 V across the three frames. The variation along $y$ near the ends of the spot motivates restricting quantitative comparisons to the mask center.

For normal profiles, the full central column averages each height over $7.917<x<12.083$ mm and $50<y<70$ mm, weighting each cell by its physical area. For each ion species, the normal velocity (m\,s$^{-1}$) is the area-averaged normal number flux divided by the area-averaged number density. A high-cadence central strip, when identified separately, uses the same $x$ extent and one $y$ cell instead. The orthogonal cuts in Fig.~\ref{fig:pic-orthogonal} illustrate the geometry and evolution, while the column average suppresses particle noise for quantitative tests.

For the main electron-temperature diagnostic, the velocity moments are pooled over the same area before subtracting the mean drift. If an overbar denotes this area average, the temperature expressed as a thermal voltage is
\[
 T_{\rm col}=\frac{m_e}{3e}
 \left(\frac{\overline{n_e\langle v^2\rangle}}{\overline{n_e}}-
 \left|\frac{\overline{n_e\mathbf u_e}}{\overline{n_e}}\right|^2\right).
\]
Here $\langle v^2\rangle$ is the within-cell mean squared speed and $\mathbf u_e$ is the within-cell mean velocity. Subtracting each cell's drift first gives the complementary diagnostic $T_{\rm cell}=\overline{n_e T_{e,\rm local}}/\overline{n_e}$. The difference includes the density-weighted variation in cell mean velocities, which is also sensitive to finite particle counts. The wall diagnostic counts incident ions on the corresponding central mask area over each time interval.

\section{Fluid theory and comparison with PIC}\label{sec:models}
This section gives the expressions used to evaluate each profile and compares their predictions with PIC. Section~\ref{sec:deriv} outlines their derivation. The analytical baseline (AB) follows ion birth, conversion, and transport in the direction normal to the mask. The trajectory-corrected semi-analytical model (TS) also follows ion acceleration and separates the energy moments of electrons born in the gas and emitted by the mask. Photon absorption and surface emission supply both models. Electron flight, ion acceleration, and plasma loss occur on different time scales. The state carried between stages and the interpretation of each output therefore change as follows.

\begin{center}
\footnotesize
\begin{tabular}{@{}p{.27\columnwidth}@{\hspace{.035\columnwidth}}p{.67\columnwidth}@{}}
\toprule
Stage & Quantities to use together\\
\midrule
Illumination & TS ion density and flux are moments of the same trajectories. Their ratio gives ion drift. The prescribed accelerating field, electron density, and electron energy moments use distinct closures.\\[2pt]
At switch-off & Surviving ions and directed fluxes initialize the afterglow. TS also carries electron spectra and surface charge through reversal. AB uses a quasineutral electron background.\\[2pt]
Negative sheath & Once ions can respond, TS iterates the ion trajectories and wall fluxes with the electron spectrum, surface charge, and Poisson field.\\
\bottomrule
\end{tabular}
\end{center}

A star on an equation number marks a result for a physical observable at the indicated stage. The accompanying text specifies how to evaluate it, including any numerical quadrature or iteration. The AlgoPlasma page \href{https://algoplasma.readthedocs.io/en/develop/rst_files/L_Physics_Models/L01_EUV_mask_plasma_1Dz.html}{L01 \textperiodcentered{} EUV-induced hydrogen plasma near a mask} provides step-by-step derivations, Python examples, and interactive comparisons of the model and PIC profiles. The \href{https://algoplasma.readthedocs.io/en/develop/papers/index.html}{Papers \& Supplementary Materials} index also links to this page under the title of this article.

\subsection{Analytical and semi-analytical profile expressions}\label{sec:expressions}
\subsubsection{Ion production and transport during illumination}
Let $t_L=100$ ns, with $t$ measured from turn-on. The metal is at $z=0$, and positive particle flux points into the gas. Subscripts $p,2,3$ denote $\mathrm H^+$, $\mathrm H_2^+$, and $\mathrm H_3^+$. The optical source extends to $S=40$ mm in the reduction. Let $F_w$ be the incident photon number flux at the wall ($\mathrm{m^{-2}\,s^{-1}}$), $R$ the dimensionless wall reflectivity, $\kappa$ the gas absorption coefficient ($\mathrm{m^{-1}}$), and $n_g$ the neutral number density ($\mathrm{m^{-3}}$). The incident and reflected photon fluxes add. Multiplying their sum by $n_g$ gives the common source factor $Q$ ($\mathrm{m^{-5}\,s^{-1}}$),
\begin{equation}
 Q(z)=n_g F_w\big(e^{\kappa z}+R e^{-\kappa z}\big),\qquad 0<z<S .
 \label{eq:source}
\end{equation}
Multiplication by the event cross section $\sigma_2$, $\sigma_p$, or $\sigma_{pp}$ ($\mathrm{m^2}$) gives the local reaction rate per unit volume ($\mathrm{m^{-3}\,s^{-1}}$). Each event produces one molecular ion, one proton, or two protons, respectively. With $\kappa=n_g(\sigma_2+\sigma_p+\sigma_{pp})$, the optical depth is $\kappa S=2.98\times10^{-4}$, permitting the incident intensity to be evaluated locally along short birth trajectories.

To obtain $F_w$, divide the pulse energy $U_\gamma=1$ mJ by the photon energy $E_\gamma$ to get the incident photon count. For a Gaussian spot of full width at half maximum $10$ mm, the fraction of these photons in the central strip of width $W=20\Delta x=4.167$ mm is $\eta_W=\operatorname{erf}[W/(2b)]/\operatorname{erf}[L_x/(2b)]$, with $b=(10~\mathrm{mm})/(2\sqrt{\ln 2})$ and box width $L_x=20$ mm. Dividing by the pulse duration and illuminated strip area, then accounting for absorption over the incident path $L=20$ mm, gives
\[
 F_w=\frac{U_\gamma}{E_\gamma}\,
     \frac{\eta_W e^{-\kappa L}}{t_L W L_y}
     =5.684\times10^{23}\ \mathrm{m^{-2}\,s^{-1}},
\]
where $L_y=110$ mm is the illuminated length and $U_\gamma$ and $E_\gamma$ are expressed in the same energy units.

Consider an ion observed at height $z$ (m) with signed normal birth velocity $w$ ($\mathrm{m\,s^{-1}}$). Tracing its straight path backward gives the birth height $z-wa$ for flight age $a$ (s). For an outward-moving ion ($w>0$), this path reaches the mask at age $z/w$. For an inward-moving ion ($w<0$), it reaches the upper edge of the optical source at age $(S-z)/|w|$. In both cases the ion must also have been born after turn-on. The maximum flight age $a_*$ (s) is the time one can trace back before reaching either turn-on or a source boundary. Thus $a_*=\min(t,z/w)$ for $w>0$ or $a_*=\min[t,(S-z)/|w|]$ for $w<0$. An ion with $w=0$ stays at the observed height and has $a_*=t$.

At constant loss frequency $\lambda$ ($\mathrm{s^{-1}}$), each birth of age $s$ contributes with survival probability $e^{-\lambda s}$. The survival-weighted accumulation time is $W_\lambda(a)=\int_0^a e^{-\lambda s}\,ds=(1-e^{-\lambda a})/\lambda$ (s). Without loss, all births in the interval count and $W_0(a)=a$. For $\lambda>0$ and $a\gg1/\lambda$, only about one mean lifetime of continuous production contributes to the surviving population. For direct births and births following a first electron collision, the relevant integrals are
\begin{align}
 D_k^\lambda&=\langle W_\lambda(a_*)\rangle_k,\quad
 M_k^\lambda=\langle wW_\lambda(a_*)\rangle_k,\nonumber\\
 J_\lambda&=\int_0^t K(z,s)W_\lambda(t-s)\,ds .
 \label{eq:birthkernel}
\end{align}
For birth channel $k$, $D_k^\lambda$ (s) is the effective accumulation time averaged over the birth velocities. Multiplying the local particle birth rate by $D_k^\lambda$ gives the surviving number density. The corresponding $M_k^\lambda$ (m) weights the same times by the signed normal velocity. Multiplying the birth rate by $M_k^\lambda$ gives the normal number flux. Two equally populated streams with velocities $+w$ and $-w$ both contribute to the density and give zero net flux. In $J_\lambda$ (s), a primary electron first collides at age $s$, leaving $t-s$ for the secondary ion population to accumulate. The averages in $D_k^\lambda$ and $M_k^\lambda$ use the single-dissociation ($k=p$), double-dissociation ($d$), or molecular recoil ($m$) spectrum. For a primary photoelectron of speed $v_g$ ($\mathrm{m\,s^{-1}}$) and first-collision frequency $\beta$ ($\mathrm{s^{-1}}$), the first-collision probability density per unit flight time ($\mathrm{s^{-1}}$) is $K(z,s)=\beta e^{-\beta s}\langle\mathbf{1}_{(0,S)}(z_b)\rangle_\Omega$. Here $z_b=z-v_gs\cos\theta$ is the birth height obtained by tracing the electron back from $z$ through its flight time $s$, with $\theta$ measured from the positive $z$ axis. The indicator $\mathbf{1}_{(0,S)}(z_b)$ equals 1 if $0<z_b<S$ and 0 otherwise. Its average over isotropic directions is the fraction of directions for which the electron originated in the illuminated gas.

For the first-collision term, the primary electron comes from non-dissociative photoionization. In the target rest frame its birth energy is $E_g=(E_\gamma-I_2)(1-m_e/m_{\mathrm H_2})=76.3934$ eV, where $I_2=15.42593$ eV is the ionization threshold. The mass factor accounts for the energy carried by the recoiling molecular ion. At this energy the total electron--$\mathrm H_2$ event cross section $\sigma_{e,\mathrm{tot}}$ includes elastic scattering, excitation, neutral dissociation, and ionization. The birth speed $v_g=\sqrt{2E_g/m_e}$ (with $E_g$ in joules) gives the first-collision frequency $\beta=n_g v_g\sigma_{e,\mathrm{tot}}=1.238\times10^8\,\mathrm{s^{-1}}$. Given that a collision occurs, the probability of channel $j$ is its share of this frequency, $b_j=\sigma_{e,j}/\sigma_{e,\mathrm{tot}}$. For dissociative ionization producing $\mathrm H^+$ and non-dissociative ionization producing $\mathrm H_2^+$, respectively, the cross sections in units of $10^{-20}\,\mathrm{m^2}$ give
\[
 \begin{aligned}
 b_p &=\frac{\sigma_{e,p}}{\sigma_{e,\mathrm{tot}}}
      \simeq\frac{0.05646452}{1.978374}\simeq0.02854,\\
 b_2 &=\frac{\sigma_{e,2}}{\sigma_{e,\mathrm{tot}}}
      \simeq\frac{1.053783}{1.978374}\simeq0.53265 .
 \end{aligned}
\]
The numerators use the electron-impact cross sections of Janev \textit{et al.}, Eqs.~(107a,b) and (106), respectively.\cite{janev4105} The first-collision approximation assigns the impact-born ions zero mean birth drift.

For the subsequent reaction $\mathrm H_2^++\mathrm H_2\to\mathrm H_3^++\mathrm H$, the conversion frequency is $\nu=n_g\langle\sigma_{23}v_{\rm rel}\rangle$. Averaging the reaction cross section [Eq.~(213) of Ref.~\onlinecite{janev4105}] times the relative speed over a 300-K Maxwellian gives $2.26195\times10^{-15}\,\mathrm{m^3\,s^{-1}}$, hence $\nu=2.73054\times10^6\,\mathrm{s^{-1}}$. AB then gives the species number densities $n_p,n_2,n_3$ ($\mathrm{m^{-3}}$),
\begin{resultformula}
\begin{align}
 n_p/Q &= \sigma_pD_p^0+2\sigma_{pp}D_d^0+\sigma_2 b_pJ_0,\nonumber\\
 n_2/(Q\sigma_2)&=D_m^\nu+b_2J_\nu,\nonumber\\
 n_3/(Q\sigma_2)&=D_m^0-D_m^\nu+b_2(J_0-J_\nu).
 \label{eq:onions}
\end{align}
\end{resultformula}
At each $(z,t)$, evaluate the age integral $J_\lambda$ in Eq.~\eqref{eq:birthkernel} and average $W_\lambda(a_*)$ over the sampled birth velocities for each channel. Replacing $D_k^\lambda$ by its velocity-weighted counterpart $M_k^\lambda$ and dropping the $J_\lambda$ terms gives the three AB normal number fluxes $\Gamma_s$ ($\mathrm{m^{-2}\,s^{-1}}$). The slow sources have zero directed flux in this approximation. Summing $n_i=n_p+n_2+n_3$ gives the AB profiles at 100~ns in Figs.~\ref{fig:bench-profiles}(d) and~\ref{fig:bench-moments}(a). Taking the ratio $u_s=\Gamma_s/n_s$ where $n_s>0$ gives the molecular-ion drift in Fig.~\ref{fig:bench-moments}(b). Panels (d)--(f) of that figure use the individual densities at $z=1.335$~mm through switch-off.

TS transports each birth at time $s$ and height $\xi$ along a trajectory $Z$ with initial normal velocity $w$. In the normal electric field $E_z$ ($\mathrm{V\,m^{-1}}$), a singly charged ion of mass $m_s$ (kg) and elementary charge $e$ (C) obeys $\dot Z=V$, $\dot V=eE_z(Z,t)/m_s$, with $Z(s)=\xi$ and $V(s)=w$. A surviving $\mathrm H_2^+$ has weight $e^{-\nu(t-s)}$. Conversion at age $r$ has weight $\nu e^{-\nu r}dr$ and gives the child a velocity $V_{\rm parent}/2+w_{\rm recoil}$ in the normal direction. Trajectories are removed at first wall contact. Let $d\mathcal B$ be the number born per unit area ($\mathrm{m^{-2}}$), weighted by the probability of the reaction history. The dimensionless weights $\chi_s$ and $W_i$ select surviving ions of terminal species $s$ and assign them linearly to grid center $i$, respectively. For cell thickness $\Delta z_i$ (m),
\begin{resultformula}
\begin{equation}
 (n_{s,i},\Gamma_{s,i})=
 \frac{1}{\Delta z_i}\int\chi_s W_i(Z)(1,V)\,d\mathcal B .
 \label{eq:raymom}
\end{equation}
\end{resultformula}
For TS, integrate the equations for $Z$ and $V$ forward from each birth through the time-dependent field, then sum the surviving trajectory weights at the observation cells. Their density sum and molecular-ion flux-to-density ratio give the TS profiles in Figs.~\ref{fig:bench-profiles}(d) and~\ref{fig:bench-moments}(a,b). The individual densities supply the illuminated samples in Fig.~\ref{fig:bench-moments}(d)--(f).

For a direct channel $k$, $d\mathcal B$ before reaction is $Q(\xi)\sigma_k g_k(w)\,d\xi\,ds\,dw$ times the product multiplicity, where $g_k$ ($\mathrm{s\,m^{-1}}$) is the probability density for normal recoil velocity, normalized by $\int g_k(w)\,dw=1$. The first-impact source integrated up to birth time supplies the slow births. A physical-cell count replaces $W_i$ by the cell indicator when passing inventories between stages.

\subsubsection{Electron density, potential, and energy during illumination}
The emission temperature expressed as a voltage is $V_s=3$ V, giving the thermal speed $v_T=(eV_s/m_e)^{1/2}$ ($\mathrm{m\,s^{-1}}$) for electron mass $m_e$ (kg). The emitted number flux $\Gamma_0$ ($\mathrm{m^{-2}\,s^{-1}}$) fixes the outgoing half-population density $n_w^+=(\pi/2)^{1/2}\Gamma_0/v_T$ ($\mathrm{m^{-3}}$). Over the initial free-flight interval the surface electron density and number flux are
\begin{resultformula}
\begin{align}
 n_{\rm ff}&=n_w^+\operatorname{erfc}[z/(\sqrt{2}v_Tt)],\nonumber\\
 \Gamma_{\rm ff}&=\Gamma_0\exp[-z^2/(2v_T^2t^2)],\nonumber\\
 n_e^{\rm AB}&=N_0+n_{\rm ff},\quad
 \Gamma_e^{\rm AB}=\Gamma_{i,\rm bg}+\Gamma_{\rm ff}.
 \label{eq:early}
\end{align}
\end{resultformula}
Here $N_0=n_i^{\rm AB}$ is the gas-background density and $\Gamma_{i,\rm bg}$ its normal number flux. At early times the emitted charge gives a wall field $E_w\simeq e\Gamma_0 t/\epsilon_0$, where $\Gamma_0=0.02 F_w$ and $\epsilon_0$ is the vacuum permittivity ($\mathrm{F\,m^{-1}}$). Equating the accumulated field impulse $e\int_0^{t_{\rm ff}}E_w\,dt$ to the thermal momentum $m_ev_T$ gives
\[
 t_{\rm ff}=\sqrt{2\epsilon_0m_ev_T/(e^2\Gamma_0)}=0.2004~\mathrm{ns}.
\]
After free flight, AB caps the emerging stationary excess by $n_{\rm ff}$ and retains the directed free-flight flux where that cap binds. It lifts the cap when $t_c\omega_{pe}[N_b(t_c)]=1$, where $\omega_{pe}(N)=(e^2 N/m_e\epsilon_0)^{1/2}$ is the angular plasma frequency ($\mathrm{rad\,s^{-1}}$) and $N_b(t)$ is the predicted gas density at 10 mm. Solving this condition gives $3.418$ ns for AB. For the TS electron moments, interpolation of the same condition on the sampled time grid gives $3.415$ ns.

\begin{figure*}[t]
\centering
\includegraphics[width=.96\textwidth]{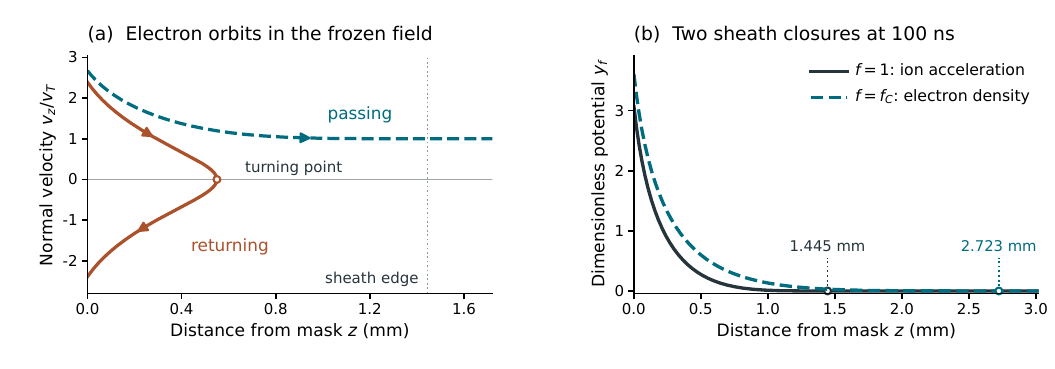}
\caption{\label{fig:sheath-branches}Electron orbits and sheath profiles at 100 ns. (a) Two example orbits in the frozen $f=1$ field have constant $v_z^2/(2v_T^2)-y_1(z)$. The lower-energy electron turns where $v_z=0$ and returns to the mask. The higher-energy electron crosses the sheath edge with finite outward velocity. (b) Profiles calculated from Eq.~\eqref{eq:inv}. At the marked heights the ion-driving field ($f=1$) vanishes and the auxiliary density closure ($f=f_C$) returns to its gas background, respectively.}
\end{figure*}

For the mature inverse sheath, the potential $\phi$ and its outer-edge value $\phi_b$ are in volts. Let $y=(\phi-\phi_b)/V_s$ be their normalized difference and $f$ the outward fraction of the edge population. The dimensionless functions $G_f$ and $H_f$ and the normalized wall barrier $B_f$ determine the spatial profile,
\begin{align}
 G_f(y)&=e^y[1+(2f-1)\operatorname{erf}\sqrt y]-1,\nonumber\\
 H_f(y)&=\int_0^y G_f(\eta)\,d\eta,\qquad
 B_f=\ln[n_w^+/(fN_b)],\nonumber\\
 z&=\sqrt{\frac{\epsilon_0 V_s}{2eN_b}}
       \int_{y_f(z)}^{B_f}\frac{d\eta}{\sqrt{H_f(\eta)}} .
 \label{eq:inv}
\end{align}
Here $N_bG_f(y)$ is the local excess electron density over the background. Its integral in normalized potential, $H_f$, sets the field strength through Poisson's equation. At the sheath edge $y_f=0$, with $y_f=0$ continued outside. AB takes $f=1$. Its mature number flux is the gas ion flux to leading order. TS obtains $f=f_C$ from the net current over the metal width (Sec.~\ref{sec:deriv}). Where its two-reservoir criterion holds, the illuminated electron-density predictions are
\begin{resultformula}
\begin{equation}
 n_e^{\rm AB}=N_0+N_bG_1(y_1),\qquad
 n_e^{\rm TS}=N_0+N_bG_{f_C}(y_{f_C}).
 \label{eq:ondensity}
\end{equation}
\end{resultformula}
To obtain $y_f(z)$, tabulate the integral in Eq.~\eqref{eq:inv} against its lower potential limit and invert the monotone distance column by interpolation. For TS, first solve the scalar floating-current condition in Eq.~\eqref{eq:floatwindow} for its amplitude and average the resulting outward fraction over the central strip. Figure~\ref{fig:sheath-branches}(b) shows the two normalized potentials. Substituting them in Eq.~\eqref{eq:ondensity} gives the 100-ns electron-density curves in Fig.~\ref{fig:bench-profiles}(a). At this time the inner TS branch covers 21 of the 64 centers up to 2.636 mm, with $f_C=0.58403$. The other centers have $n_e=N_0$. The TS density background in this frame remains $n_i^{\rm AB}$ even where $\sum_s n_s^{\rm TS}$ has acquired a pronounced peak.

The force in Eq.~\eqref{eq:raymom} uses the $f=1$ first integral throughout illumination. To allow the field to grow from zero, TS replaces the upper limit $B_1$ and the density scale $N_b$ in Eq.~\eqref{eq:inv} by
\begin{resultformula}
\begin{align}
 B_*&=\min\!\left[B_1,\frac{e\Gamma_0v_T}{\epsilon_0V_s}
                      \sqrt{\frac{\pi}{8}}t^2\right],\quad
 N_* = n_w^+ e^{-B_*},\nonumber\\
 E_z &= \sqrt{2eN_*V_sH_1(y)/\epsilon_0},\nonumber\\
 \phi(z)-\phi(z_r)&=V_s[y(z)-y(z_r)] .
 \label{eq:force}
\end{align}
\end{resultformula}
Once the sheath integral is inverted with $B_*$ and $N_*$, Eq.~\eqref{eq:force} gives the driving field $E_z$ and the potential relative to a reference height $z_r$. The $t^2$ term describes the initial field buildup, while $B_1$ caps the barrier at its stationary value. For mature AB use $B_*=B_1$, $N_*=N_b$. At 100~ns the ion-driving edge is at 1.445 mm, whereas the auxiliary TS electron-density edge lies at 2.723 mm. The driving potential ($f=1$) fixes the turning points in Fig.~\ref{fig:sheath-branches}(a) and supplies the 100-ns potential difference compared with PIC in Sec.~\ref{sec:comparison}. The $f=f_C$ profile enters the TS density closure.

During illumination the field to use for ion motion is the driving field in Eq.~\eqref{eq:force}. Combining the reported TS ion and electron densities gives a different Poisson source. For example, in the cell centered at 1.624~mm at 100~ns, the driving field vanishes at both faces, while the cell-averaged charge density divided by $\epsilon_0$ is $3.15\times10^6~\mathrm{V\,m^{-2}}$. The field iteration in the negative afterglow sheath is specified separately in Eq.~\eqref{eq:feedback}.

Temperatures below are thermal voltages (V), numerically equal to the corresponding thermal energies in eV. During illumination AB prescribes the emission temperature throughout the column. TS adds the velocity distributions $f_g$ and $f_w$ of gas and wall electrons ($\mathrm{s^3\,m^{-6}}$). Their moments are the number density $N$ ($\mathrm{m^{-3}}$), the vector number flux $\mathbf J$ ($\mathrm{m^{-2}\,s^{-1}}$), and the second moment $Q_v=(m_e/e)\int v^2(f_g+f_w)\,d^3v$ ($\mathrm{V\,m^{-3}}$). After the electron collective-response time $t_c$, the TS temperature also contains a residual carried over from sheath formation. The expressions are
\begin{resultformula}
\begin{align}
 T_e^{\rm AB}&=V_s=3~\mathrm{V},\nonumber\\
 T_e^{\rm TS}&=\frac{Q_v}{3N}
   -\frac{m_e}{3e}\left|\frac{\mathbf J}{N}\right|^2+\frac{K_T}{N}.
 \label{eq:temp}
\end{align}
\end{resultformula}
Figure~\ref{fig:bench-moments}(c) compares these profiles with PIC at 10~ns. For TS, evaluate $N$, $\mathbf J$, and $Q_v$ by velocity quadrature over the gas collision histories and over outward and returning wall electrons (Sec.~\ref{sec:deriv}). The first term includes all kinetic energy, and the second subtracts the energy of the mean drift. The term $K_T$ ($\mathrm{V\,m^{-3}}$) transports the residual thermal pressure at sheath formation, expressed as pressure divided by $e$. The moment normalization $N$ belongs to the two populations in this equation. Using the separately closed $n_e$ of Eq.~\eqref{eq:ondensity} changes the predicted temperature. The electron flux, returned separately for the central column, includes transverse current closure at late illumination [Eq.~\eqref{eq:return}].

\subsubsection{Switch-off and afterglow}\label{sec:switchoff}
Let $\tau=t-t_L$ be the time since switch-off (s). Terminating photon absorption and surface emission leaves pre-existing electrons in flight. Here $Q(z)$ is the optical source factor and $K(z,s)$ the probability density for a primary electron to collide first at age $s$. Per unit event cross section, the first-collision rate per unit volume ($\mathrm{m^{-5}\,s^{-1}}$) remaining from a constant optical source is $Q(z)\int_\tau^{t_L+\tau}K(z,s)\,ds$. Thus both inventories and collision sources survive the light edge. For the ions, the switch changes the source and preserves the arriving populations. For electrons, AB treats the return to the mask as instantaneous on the ion transport scale. At the first cell center ($0.041$~mm), the 100-ns AB electron density is $19.59\times10^{15}~\mathrm{m^{-3}}$; applying the quasineutral afterglow closure to that same ion state gives $0.64\times10^{15}~\mathrm{m^{-3}}$. The rapid return of the excess electrons is unresolved in AB. TS follows their return and the accompanying change in wall charge before it activates ion feedback.

AB uses a cooling time $t_h$ to calculate the electron thermal voltage and the integrated ambipolar diffusivity $H(\tau)$ ($\mathrm{m^2}$),
\begin{resultformula}
\begin{align}
 T_e^{\rm AB}&=(3~{\rm V})/(1+\tau/t_h)^2,\quad t_h=679.178~{\rm ns},\label{eq:heatclock}\\
 H(\tau)&=\mu\int_0^\tau[T_i+T_e^{\rm AB}(s)]
           [1-e^{-\nu_m(\tau-s)}]\,ds .
 \nonumber
\end{align}
\end{resultformula}
The temperature follows by direct substitution of the delay $\tau$; its afterglow errors appear in Table~\ref{tab:bench-errors}. The second line is a definite integral of this known temperature history. The diffusion clock $H$ measures how far the ion profile has spread. A freely spreading packet acquires a normal displacement variance $2H$. The gas temperature fixes the ion thermal voltage $T_i=k_{\rm B}T_g/e=0.02585$ V. The mixture drag derived in Sec.~\ref{sec:abdark} gives the ion mobility $\mu=30.0103\ {\rm m^2\,V^{-1}\,s^{-1}}$, and momentum-relaxation frequency $\nu_m=1.27584\times10^6\,{\rm s}^{-1}$. The baseline transports the direct protons with velocity-dependent drag held at its birth value, transfers charge to the molecular species, and applies a half-space diffusion kernel (Sec.~\ref{sec:abdark}). Separating the directly photogenerated protons and their descendants from the remaining ion sources gives the final species profiles. Let $(n_j^b,\Gamma_j^b)$ be the molecular-origin and impact-born terms of Eq.~\eqref{eq:abmol}. For direct-proton births ending as species $j$, $F_j$ is the density contribution per unit event cross section ($\mathrm{m^{-5}}$). The image kernels $K_\pm$ ($\mathrm{m^{-1}}$) impose reflecting and absorbing boundaries, respectively, and $X_v$ is the dimensionless finite-beam factor. The brackets average the birth spectrum and include the event cross section and multiplicity. With diffusivity $D=dH/d\tau$ ($\mathrm{m^2\,s^{-1}}$), normal birth velocity $v_z$, and drag rate $\gamma$ ($\mathrm{s^{-1}}$), AB gives
\begin{resultformula}
\begin{align}
 n_j&=n^b_j+\Big\langle X_v\int_0^\infty K_-F_j\,d\xi\Big\rangle_\sigma,\nonumber\\
 \Gamma_j&=\Gamma^b_j-D\partial_z(n_j-n_j^b)\nonumber\\
 &\quad+\Big\langle v_ze^{-\gamma\tau}X_v\int_0^\infty K_+F_j\,d\xi
                 \Big\rangle_\sigma ,
 \label{eq:aball}
\end{align}
\end{resultformula}
At each observation time the AB profiles follow by quadrature of the birth and conversion histories and by convolution over source height $\xi$ with the image kernels (Sec.~\ref{sec:abdark}). The afterglow portions of the AB curves in Fig.~\ref{fig:bench-moments}(d--f) give the three $n_j$ at $z=1.335$ mm. Their sum gives the AB ion profiles at $t=1$ and $20~\mu$s in Fig.~\ref{fig:bench-profiles}(e,f). The corresponding AB electron closure is
\begin{resultformula}
\begin{equation}
 n_e^{\rm AB}=n_i^{\rm AB},\qquad
 u_e^{\rm AB}=\frac{-H'\partial_z n_i^{\rm AB}
                 +e^{-\nu_m\tau}\Gamma_{i,L}}{n_i^{\rm AB}} ,
 \label{eq:abdarkne}
\end{equation}
\end{resultformula}
where $\Gamma_{i,L}$ is the total birth-recoil flux at switch-off and $H'$ is the instantaneous diffusivity. The velocity uses the spatial derivative of the ion profile just calculated. Its density counterpart, $n_e^{\rm AB}=n_i^{\rm AB}$, gives the AB curves in Fig.~\ref{fig:bench-profiles}(b,c). Quasineutral continuation to the first cell gives AB no resolved negative-sheath potential in the afterglow.

TS carries forward the physical-cell ion number, normal momentum and second moment at $t_L$, together with gas and wall electron energy spectra. The initial positive surface charge $\sigma_L=\epsilon_0 E_w(t_L)$ decreases as electrons reach the metal. The reversal delay $\tau_r$ is the first zero of the surface charge,
\[
 0=\sigma_L+e\big[(G_i^L-G_e^0)\tau_r-\mathcal F_{\rm ret}(\tau_r)\big].
\]
Here $G_i^L$ is the inward ion flux at switch-off and $G_e^0=n_bv_T\sqrt{2/\pi}$ the inward reservoir electron flux with zero barrier. The fluence $\mathcal F_{\rm ret}(\tau)$ (m$^{-2}$) counts electrons emitted during the pulse whose calculated round trips in the switch-off field end within the next $\tau$ seconds. With $\sigma_L=5.336\times10^{-7}$ C\,m$^{-2}$, evaluate the return fluence from the orbits and find the first positive root of the charge balance. This gives $\tau_r=0.745$ ns.

The subsequent frozen-ion field is used until a proton can respond on the local plasma timescale, $\tau_i=\sqrt{\epsilon_0m_p/(e^2n_b)}=26.084$ ns. Find the matching height by a scalar root search on the AB switch-off profile, $z_b=3\sqrt{\epsilon_0V_s/[e n_i^{\rm AB}(z_b,t_L)]}$. This gives $z_b=1.327$ mm and $n_b=n_i^{\rm AB}(z_b,t_L)=8.480\times10^{14}$ m$^{-3}$. TS advances the ion trajectories in the prescribed field up to $\tau_i$. The electron density during reversal subtracts the missing outgoing and returning populations from the pre-existing emission distribution. At the two saved early delays near 0.5 and 1 ns, the near-wall density and flux retain a local electron trajectory calculation with Ru surface interaction. Thus $\tau_r$ marks charge reversal, whereas $\tau_i$ marks the onset of feedback from the mobile ions. Both are delays measured from switch-off.

After $\tau_i$, TS solves the half-space charge balance over the diagnostic column of height $L=20$ mm. Let $A$ be an energy scale in volts, $B>0$ the wall barrier in units of $A$, $\psi=-\phi/A$ relative to the reservoir, and $x$ the local kinetic energy in units of $eA$. The logarithmic depletion $\ell$ of the reference Maxwellian retains memory of the two initial spectra. The angular cutoff $\mu_c$, the energy weight $R_x$, and its integral $\mathcal N$ are all dimensionless. For $0\leq\psi\leq B$ set
\begin{resultformula}
\begin{align}
 \mu_c&=\min[1,\sqrt{(B-\psi)/x}],\quad
 R_x=\sqrt{x}\,e^{-x-\psi-\ell(x+\psi)},\nonumber\\
 \mathcal N(\psi)&=\int_0^\infty R_x(1+\mu_c)/2\,dx,\nonumber\\
 n_e^{\rm TS}&=n_{\rm ref}\mathcal N(\psi)/\mathcal N(0),\qquad
 T_e^{\rm TS}=A\,\mathcal G(\psi).
 \label{eq:spectrum}
\end{align}
\end{resultformula}
The last line gives the local electron density and temperature. At each time step, quadrature over electron energy gives $\mathcal N$ and $\mathcal G$ as functions of $\psi$; the local potential comes from the field calculation below. The TS density gives the curves in Fig.~\ref{fig:bench-profiles}(b,c), and the resulting temperature gives the TS afterglow errors in Table~\ref{tab:bench-errors}. Here $\mathcal G$ is the dimensionless central energy moment defined in Eq.~\eqref{eq:angularT}, $n_{\rm ref}=n_i(10\ {\rm mm})$ uses physical-cell ion density, and $A=T/\mathcal G(0)$ sets the reservoir temperature $T$. Thus $n_{\rm ref}$ fixes the density at the reservoir, while $\mathcal N(\psi)/\mathcal N(0)$ scales this density to the local potential. Positive-potential pockets use $n_e=n_{\rm ref}\exp(\phi/T)$ and $T_e=T$. This local trapped-population approximation reached $\phi/T=0.313$ in this case.

With positive one-way ion and electron number fluxes toward the wall, $G_i=\sum_s G_{s,w}$ and $G_e$ ($\mathrm{m^{-2}\,s^{-1}}$), the field and the signed net electron velocity are obtained from
\begin{resultformula}
\begin{align}
 \partial_z E_z&=\frac{e}{\epsilon_0}(n_i^{\rm TS}-n_e^{\rm TS}),
 \quad E_z=-\partial_z\phi,\quad E_z(L)=0,\nonumber\\
 \phi_w&=-AB,\qquad \epsilon_0\partial_t E_w=e(G_i-G_e),\nonumber\\
 u_e^{\rm TS}&=\frac{\sum_s\Gamma_s+(\epsilon_0/e)\partial_tE_z}
                      {n_e^{\rm TS}} .
 \label{eq:feedback}
\end{align}
\end{resultformula}
An excess of ion hits over electron hits increases the wall charge. In the gas, the displacement current accounts for the difference between the ion and electron charge transport as the field changes. The wall potential $\phi_w$ is in volts, and $\epsilon_0\partial_t E_w$ is the displacement current density at the wall ($\mathrm{A\,m^{-2}}$). The closure assumes zero normal total current and neglects net transverse charge divergence and variation of the field behind the metal. The spectrum supplies $G_e$ from its first moment. The ion supply includes first hits by surviving trajectories and a modeled scattered population. At each step a scalar root search adjusts the barrier $B$ to satisfy the wall-current balance. For each trial barrier, a finite-volume Poisson solve with damped Newton iterations gives $\phi$ and $E_z$. The spectrum and reservoir energy advance in time [Eq.~\eqref{eq:energy}]. The ion trajectories are then recomputed in the updated field, and this procedure is repeated over the pulse afterglow. The voltage differences at 300 ns and $20~\mu$s reported in Sec.~\ref{sec:comparison} come from this field solve. For the afterglow ions write $\mathbf m_j=(n_j,\Gamma_j)$, so that $u_j$ is the ratio of the second component to the first. Directed survivors and ions transferred to a scattered population give $\mathbf m_{j,\rm kin}$. In the molecular-ion matching layer, $\mathbf m_{j,\rm ref}$ supplies a finite inward flux. The TS profiles are
\begin{resultformula}
\begin{equation}
 \mathbf m_j^{\rm TS}=\omega_j\mathbf m_{j,\rm ref}
          +\alpha_j(1-\omega_j)\mathbf m_{j,\rm kin}.
 \label{eq:ionmix}
\end{equation}
\end{resultformula}
The weight $\omega_j$ follows the local inventory turnover [Eq.~\eqref{eq:turnover}], and the dimensionless normalization $\alpha_j$ preserves the column inventory. The proton branch has $\omega_p=0$. The density component gives the TS afterglow species histories in Fig.~\ref{fig:bench-moments}(d--f). Summing over species gives the TS curves in Fig.~\ref{fig:bench-profiles}(e,f).

\subsection{Comparison with the three-dimensional PIC calculation}
\label{sec:comparison}

\begin{figure*}[t]
\centering
\includegraphics[width=.96\textwidth]{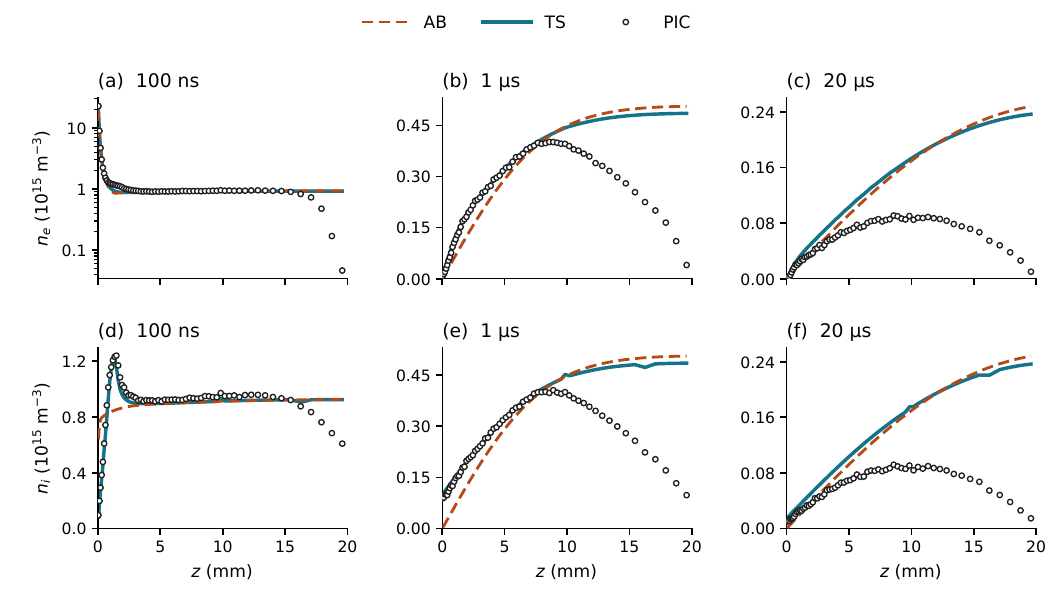}
\caption{Central-column electron density (top) and total positive-ion
density (bottom), both in $10^{15}$~m$^{-3}$, from the illuminated mask at $z=0$ to the opposite
PIC boundary at 20~mm. The columns show the end of illumination, the
early afterglow, and the end of the first period. Panel (a) has a
logarithmic ordinate to resolve the near-wall electron excess. The
remaining ordinates are linear and are scaled separately. Lines
connect model samples at the PIC cell centers, and open circles are
the corresponding PIC values.}
\label{fig:bench-profiles}
\end{figure*}

We sample both descriptions at the 64 nonuniform cell centers of the
full central PIC column. Time is measured from first illumination.
The 100-ns sample is the illuminated endpoint, and $20~\mu$s is the
end of the first period. Figure~\ref{fig:bench-profiles} compares the
two charge carriers separately. At 100~ns the density of electrons
falls by more than an order of magnitude over the first millimeter.
The positive-ion density instead peaks outside the surface layer.
At $1~\mu$s the PIC densities have a broad interior maximum. Both
models reproduce the rise away from the mask but retain too many
particles toward the upper boundary. The excess occupies a substantial
fraction of the column by $20~\mu$s.

With $n_i=n_p+n_2+n_3$ the total positive-ion density, the entries below compare the same height intervals in the models and PIC. To keep the comparison independent of grid stretching, we
measure a density error in a specified window $\mathcal W$ by
\begin{equation}
 \mathcal E_{n}=100\,
 \frac{\sum_j h_j\,|n_j-n_j^{\rm PIC}|}
      {\sum_j h_j\,n_j^{\rm PIC}}
 \quad(\%).
 \label{eq:bench-error}
\end{equation}
Here $h_j$ (m) is the length of the intersection of cell $j$ with $\mathcal W$, and $n_j$ and $n_j^{\rm PIC}$ are its model and PIC number densities. The interval 0--3~mm includes 22 complete cells and part of the next. For temperature, we report the mean of $|T_e-T_e^{\rm PIC}|$ in eV,
weighted by the PIC electron column density $n_e^{\rm PIC}h_j$ (m$^{-2}$) in each cell. Both metrics use common finite
samples with defined model values. PIC velocity and temperature
comparisons require an effective particle count of at least ten for
the species within each cell. We retain the baseline's documented
extensions, including its 3-eV illuminated temperature assumption.
All entries in Table~\ref{tab:bench-errors} are single-frame errors
against one kinetic realization. All 64 heights contribute to each full-height entry in the table. The quoted peak positions identify
grid cells. Resolving smaller differences would require a refinement
study and an estimate of particle-sampling uncertainty.

\begin{table}[t]
\centering
\caption{AB / TS errors in the central column. The first two pairs
give $\mathcal E_{n_i}$ (\%), and the last gives the electron-temperature
error (eV). Heights are measured from the mask.}
\label{tab:bench-errors}
\begingroup\small\setlength{\tabcolsep}{3pt}
\begin{tabular}{rccc}
\hline\hline
$t$ (ns) & $n_i$, 0--3 mm & $n_i$, 0--20 mm & $T_e$, 0--20 mm\\
\hline
10     & 4.7 / 3.8    & 2.3 / 2.2     & 4.11 / 0.68\\
100    & 25.1 / 5.6   & 9.9 / 6.7     & 2.13 / 0.82\\
150    & 16.1 / 6.3   & 13.1 / 11.5   & 0.44 / 0.05\\
500    & 24.4 / 4.3   & 34.4 / 29.2   & 0.07 / 0.17\\
1000   & 42.8 / 4.0   & 48.9 / 40.3   & 0.08 / 0.13\\
5000   & 33.8 / 13.0  & 75.8 / 72.1   & 0.014 / 0.132\\
20000  & 15.1 / 39.6  & 149.1 / 152.0 & 0.003 / 0.068\\
\hline\hline
\end{tabular}\endgroup
\end{table}

\begin{figure*}[t]
\centering
\includegraphics[width=.96\textwidth]{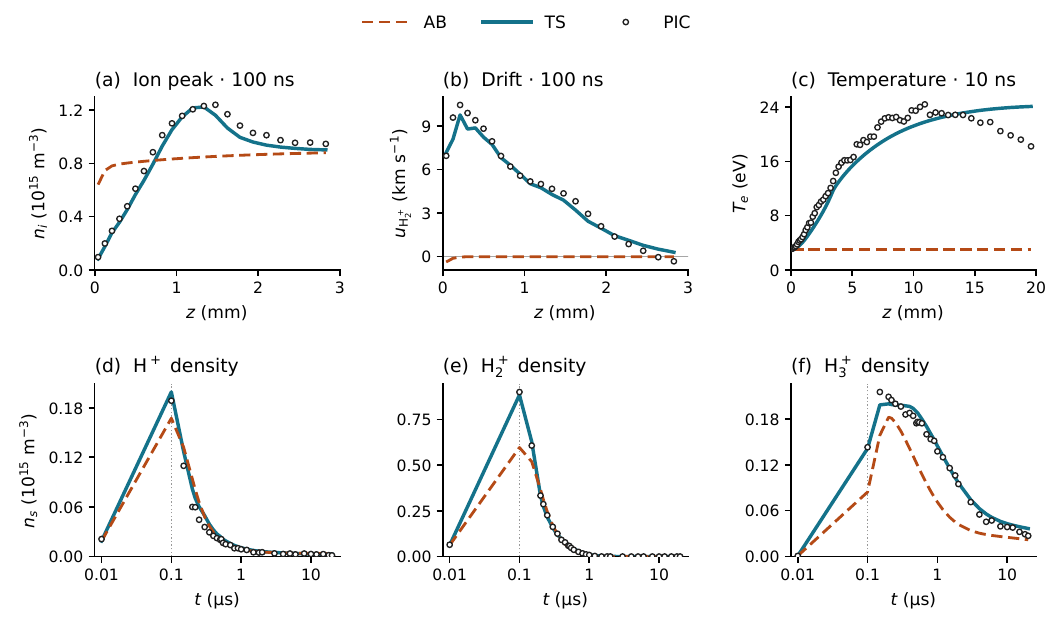}
\caption{Local tests of the closures. (a,b) Near-mask total ion
density ($10^{15}$~m$^{-3}$) and signed $\mathrm H_2^+$ drift (km/s) at 100~ns. Positive drift
points away from the mask. (c) Electron scalar temperature (eV) across
the column at 10~ns. (d--f) Species densities at the fixed cell
center $z=1.335$~mm. The vertical dotted line marks switch-off.
The time axes are logarithmic. Curves connect the actual archived
times without implying additional temporal resolution, in particular
between the 10- and 100-ns illuminated snapshots.}
\label{fig:bench-moments}
\end{figure*}

The peak and the directed molecular-ion flow provide more
discriminating tests than a column average
[Fig.~\ref{fig:bench-moments}(a,b)]. At 100~ns the maximum $n_i$
lies at 1.335~mm in TS and 1.476~mm in PIC. These adjacent cells are 0.138 and 0.144~mm wide, and their PIC densities differ by only 0.72\%. At the former position,
AB, TS, and PIC give $n_i=(0.848,1.225,1.232)\times
10^{15}$~m$^{-3}$ and $u_{\rm H_2^+}=(-0.0025,4.28,4.67)$~km/s,
respectively. Including the illuminated sheath force recovers both
the concentration of ions and the outward drift. The density of
electrons at this point is still 21\% low in TS. Its independently
closed electron population need not follow the new ion peak. The
species histories in Fig.~\ref{fig:bench-moments}(d--f) also show
that TS captures the delayed rise of $\mathrm H_3^+$ while
$\mathrm H_2^+$ depletes.

To isolate the effect of acceleration, we repeated the trajectory calculation with identical birth and reaction quadratures on a refined grid. Setting the field to zero gives $u_{\rm H_2^+}=-0.003$~km/s at 1.335~mm. Freezing the potential at the midpoint of each flight segment gives $+4.00$~km/s and forms a density peak at 1.200~mm. Resolving the field during each segment gives $+4.34$~km/s and moves the peak to 1.335~mm. The corresponding full-height density errors are 9.72\%, 7.06\%, and 6.66\%. Thus a spatially varying sheath force can produce a concentration of outward-moving ions even in the segmentwise frozen calculation. Resolving its time dependence improves the peak location in this case. The forward calculation generates the profiles from the pulse, gas, surface, and birth-spectrum inputs. A separate scoring step reads the PIC reference.

Electron temperature tests how much of the velocity distribution the closure retains.
At 10~ns PIC gives $T_e>20$~eV in part of the upper gas while the
near-mask group remains cold [Fig.~\ref{fig:bench-moments}(c)].
Evaluating the gas and surface energy moments separately in TS recovers much
of this gradient. The baseline assigns one temperature throughout the illuminated
gas. The first millimeter carries 72\% of the density weight at this time. Weighting each height interval by its thickness alone gives temperature errors of 15.58~eV (AB) and 2.05~eV (TS) over the full column. Subtracting the local drift before averaging the PIC cells also favors TS. Toward the upper wall the TS temperature continues to rise where PIC
shows a downturn. At 500~ns AB gives a weighted
electron-temperature error of 0.072~eV,
and TS gives a larger error of 0.17~eV. For a gauge-independent
field test, take $\Delta\phi=\phi(1.335~{\rm mm})-
\phi(9.842~{\rm mm})$. At 100~ns the illuminated accelerating
potentials of AB and TS give approximately $+1.2\times10^{-4}$~V
against $-1.00$~V in PIC. At 300~ns the TS feedback calculation
gives $-1.98$~V against $-1.95$~V in PIC. By $20~\mu$s it gives
$-0.127$~V against $-0.004$~V. At pulse end the density and potential tests thus probe different closures. The ion trajectories can reproduce the density peak even when the model
misses the voltage variation across the surrounding gas.

\begin{figure}[tb]
\centering
\includegraphics[width=.98\columnwidth]{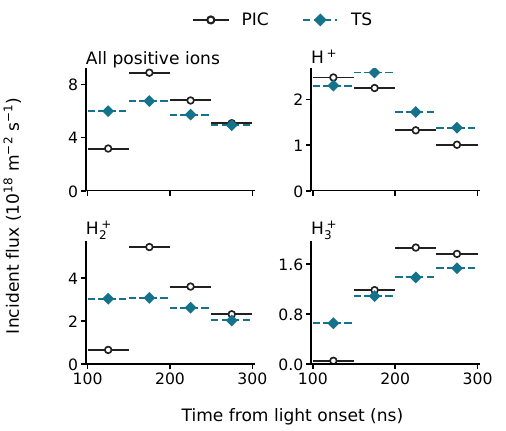}
\caption{\label{fig:mask-flux}One-way ion flux to the $4.167\times20$~mm$^2$ central mask aperture. Each segment spans a 50-ns counting window. PIC divides the incident particle weight by aperture area and window duration. The TS values are its incident flux averaged over the same interval. In the first interval the PIC effective hit counts are 7938, 2301, and 168 for $\mathrm H^+$, $\mathrm H_2^+$, and $\mathrm H_3^+$, respectively.}
\end{figure}

The outward molecular-ion drift at the density peak is a local gas observable. For the load on the mask, Fig.~\ref{fig:mask-flux} compares the one-way flux of ions that actually reach the metal. In the first 50~ns after switch-off, TS gives $6.00\times10^{18}$~m$^{-2}$\,s$^{-1}$ compared with $3.18\times10^{18}$~m$^{-2}$\,s$^{-1}$ in PIC. The proton flux in TS is 0.93 times the PIC value, whereas the $\mathrm H_2^+$ flux is 4.69 times the PIC value. From 250 to 300~ns, the total flux agrees to within 3\%. Thus the near-wall peak and outward flow at switch-off are better predicted than the early return of molecular ions to the mask.

The top boundary and the late particle inventory set limits on this
comparison. The finite PIC volume terminates at 20~mm.
The one-dimensional theory treats the upper side as open and allows ions born in the extended source between 20 and 40~mm to enter the column. At $1~\mu$s the TS total-ion density error is 4.0\% within 3~mm of the mask and 40.3\% over the full height. At $20~\mu$s the
ion column inventories $\sum_j n_{i,j}\Delta z_j$ are
$(3.08,3.14,1.24)\times10^{12}$~m$^{-2}$ for AB, TS, and PIC,
respectively. The near-mask error also grows, reaching 40\% for TS
over 0--3~mm. Separating axial losses from lateral escape and transport errors requires matching both the upper boundary and the extent of the ionizing source.

\section{Derivation from the fluid balances}\label{sec:deriv}

\subsection{Balance laws and ion flight during illumination}
At turn-on, ions born in the illuminated gas can reach a given height only from a finite range of birth positions. As the mask charges, its field changes which ions reach that height and how fast they cross it. Both descriptions start from the same planar balances of particle number, normal momentum and kinetic energy,
\begin{align}
 \partial_t n_s+\partial_z\Gamma_s&=\langle1\rangle_{\mathcal C_s},\nonumber\\
 m_s\partial_t\Gamma_s+\partial_z\Pi_s
   &=q_sn_s E_z+\langle m_sv_z\rangle_{\mathcal C_s},\nonumber\\
 \partial_t\mathcal E_s+\partial_z\mathcal Q_s
   &=q_s E_z\Gamma_s+\langle m_sv^2/2\rangle_{\mathcal C_s}.
 \label{eq:momentstart}
\end{align}
For species $s$ of mass $m_s$ and signed charge $q_s$, the velocity distribution $f_s$ gives the density $n_s=\int f_s\,d^3v$, normal number flux $\Gamma_s=\int v_z f_s\,d^3v$, and momentum flux $\Pi_s=m_s\int v_z^2f_s\,d^3v$ (Pa). The kinetic-energy density $\mathcal E_s$ (J\,m$^{-3}$) changes through its flux $\mathcal Q_s$ (W\,m$^{-2}$), field work $q_sE_z\Gamma_s$, and collisions or particle production. Each source moment $\langle a\rangle_{\mathcal C_s}=\int a\mathcal C_s\,d^3v$ counts the corresponding change due to births, reactions and neutral collisions. Applying these planar balances to a strip of finite width requires a model for lateral exchange. The beam and aperture factors below account for selected transverse fluxes.

\begin{figure}[tb]
\centering
\includegraphics[width=.98\columnwidth]{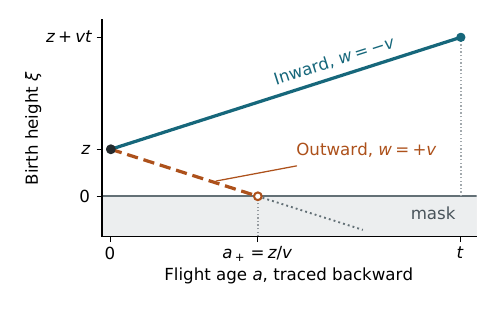}
\caption{\label{fig:ion-characteristics}Ion birth heights traced back from $z$ for the two streams in Eq.~\eqref{eq:twobeam}, with $0<z<vt$ and $S-z>vt$. The outward stream reaches the mask at age $z/v$. Its dotted continuation would require births inside the metal. The inward stream can reach $z$ from births as early as turn-on.}
\end{figure}

In the analytical baseline (AB), an ion born with normal velocity $w$ keeps that velocity during illumination. At height $z$ and time $t$, tracing its path backward to turn-on or to the boundary of the source gives the available birth interval $a_*$. Consider two equal groups born with velocities $+v$ and $-v$, at a combined rate $q$ (m$^{-3}$\,s$^{-1}$), and neglect conversion. If $S-z>vt$, the stream moving toward the mask can draw on births throughout $t$. For the outward stream, tracing back reaches the mask after $z/v$ [Fig.~\ref{fig:ion-characteristics}]. Adding the two densities and taking their signed flux gives
\begin{align}
 a_+&=\min(t,z/v),\quad n=\tfrac12 q(t+a_+),\nonumber\\
 \Gamma_z&=\tfrac12 qv(a_+-t),\quad
 u_z=v(a_+-t)/(t+a_+).
 \label{eq:twobeam}
\end{align}
Within $z<vt$, fewer outward-moving ions reach the observation point, so the net flux points toward the mask. To recover the AB species profiles in Eq.~\eqref{eq:onions}, average these birth intervals over each recoil spectrum. For $\mathrm H_2^+$ born a time $a$ earlier, $e^{-\nu a}$ is the probability of surviving conversion and $1-e^{-\nu a}$ is the fraction now present as $\mathrm H_3^+$. Births following a primary electron's first collision enter with the time remaining after that collision [Eq.~\eqref{eq:birthkernel}].

The trajectory-corrected model (TS) allows the sheath field to accelerate each ion. If the outward field decreases with height, the ions nearer the mask accelerate more strongly and approach the ions ahead of them. An initially uniform layer can therefore develop a density peak even while moving away from the mask. Summing the surviving trajectories in Eq.~\eqref{eq:raymom} gives the peak position and the flux.

\subsection{Emission, return current, and energy during illumination}
In free flight, an emitted electron reaches height $z$ by time $t$ only if $v_z>z/t$. Integrating the emitted half-Maxwellian over these velocities gives Eq.~\eqref{eq:early}. Once a positive wall potential develops, it turns back electrons with insufficient normal energy [Fig.~\ref{fig:sheath-branches}(a)]. Conservation of energy along a stationary orbit sets the returning velocity interval, $|v_z|<v_T\sqrt{2y}$, where $y=(\phi-\phi_b)/V_s$. Its Maxwellian integral gives the factor $\operatorname{erf}\sqrt{y}$. Weighting the outgoing and incoming populations at the sheath edge gives the excess electron density $N_bG_f(y)$ for outward fraction $f$. Multiplication of Poisson's equation by $\partial_z y$ and integration from the zero-field edge yield Eq.~\eqref{eq:inv}. AB takes $f=1$. TS uses this same branch for the force on ions [Eq.~\eqref{eq:force}].

The early electron and ion approximations have distinct small-time limits. For a neutral gas background and zero field far from the mask, integrating the free-flight electron charge in Eq.~\eqref{eq:early} gives the outward field
\[
 E_{\rm ff}(z,t)=\frac{e\Gamma_0t}{\epsilon_0}
 \left[e^{-\eta^2}-\sqrt{\pi}\,\eta\,{\rm erfc}(\eta)\right],
 \qquad \eta=\frac{z}{\sqrt{2}v_Tt}.
\]
At the mask this field grows as $t$ and sets the electron free-flight time through its impulse. For ions, Eq.~\eqref{eq:force} starts with $B_*\propto t^2$ and $N_*\to n_w^+$. Since $H_1(y)\sim4y^{3/2}/(3\sqrt{\pi})$ as $y\to0^+$, its wall field starts as $t^{3/2}$. Thus the ion trajectories approximate the field during the initial electron transit with a growing inverse-sheath profile.

In a paired startup test, we substituted $E_{\rm ff}(z,t)$ for the ion-driving field through $t_{\rm ff}$ and used Eq.~\eqref{eq:force} thereafter. Both calculations split the birth-time quadrature and trajectory steps at $t_{\rm ff}$ and resolved the early force. At 100~ns the peak remained in the same cell (1.335~mm); the column integral of the absolute change in ion density divided by the reference ion inventory was $2.9\times10^{-9}$. This test assesses the sensitivity of the pulse-end ions to the first 0.2004~ns of acceleration. The electron transit itself is described by Eq.~\eqref{eq:early}.

For the mature TS electron density, floating current balance applies over the whole metal interval $M$. The central strip $C$ can therefore carry a net current. TS assumes that the local odds of outward motion, $p/(1-p)$, scale with the Gaussian illumination $g(x)=\exp[-(x/b)^2]$. The floating condition fixes the amplitude $k$, and averaging over $C$ gives the fraction used in Eq.~\eqref{eq:ondensity},
\begin{align}
 p(x)&=\frac{k g(x)}{1+k g(x)},&
 0&=\int_M g(2p-1-\beta_i)\,dx,\nonumber\\
 f_C&=\frac{\int_C g p\,dx}{\int_C g\,dx}.
 \label{eq:floatwindow}
\end{align}
Here $\beta_i=\Gamma_{i,M}/(\sqrt{2/\pi}\,v_TN_b)$ is the signed wall ion number flux normalized to the electron flux scale. This density closure requires two thermal crossings of the metal width and a displacement-to-particle current ratio below 0.1. These two thresholds select the regime in which TS treats the strip as supplied by both electron populations. The finite-edge inverse-sheath integral also assumes $B_f>0$ and $f>1/2$. At $f=1/2$ the edge becomes asymptotic; for $f<1/2$ the first integral is negative near $y=0$.

During sheath formation, TS counts outward and returning electrons whose flight times allow them to reach $z$. After two thermal crossing times, TS approximates the plasma beyond the sheath as a region of constant conductivity in which current can return laterally. At height $h=(z-z_e)_+$ above the density-sheath edge, the resulting normal number flux is
\begin{resultformula}
\begin{equation}
 \Gamma_e=\Gamma_{i,\rm bg}
   +\left\langle\int_M
   \frac{h\,g_J(x')\,dx'}{\pi[h^2+(x-x')^2]}
   \right\rangle_C+\delta\Gamma_q .
 \label{eq:return}
\end{equation}
\end{resultformula}
The excess electron over ion boundary flux $g_J$ integrates to zero over $M$. The kernel samples a wider interval as $h$ grows and takes its boundary value at $h=0$. Dividing this flux by the independently calculated electron density gives the signed mean velocity. The background ion flux $\Gamma_{i,\rm bg}$ precedes the ion trajectory update. The matching term $\delta\Gamma_q$ carries the flux continuously across the switch and relaxes on the electron direction-relaxation time (6.07~ns).

AB assigns the emission temperature throughout the column. TS sums gas-born and wall-emitted electron distributions and removes the mean drift energy in Eq.~\eqref{eq:temp}. At the collective-response time $t_c$, the new moment closure gives $T_{\rm mom}$ (V). To preserve the preceding temperature, TS carries the difference as a residual $K_T$ (V\,m$^{-3}$),
\begin{align}
 K_T&=e^{-\nu_\epsilon\Delta t}\mathcal A_{\sigma^2/2}K_{T0},\nonumber\\
 K_{T0}&=N(t_c)[T_e(t_c)-T_{\rm mom}(t_c)] .
 \label{eq:heatmemory}
\end{align}
Here $\Delta t=t-t_c$ and $N$ is the density of the two electron populations. The operator $\mathcal A_{\sigma^2/2}$ spreads the residual over the cold-electron displacement variance $\sigma^2$ (m$^2$) and accounts for the finite sampling aperture. The energy-loss rate $\nu_\epsilon$ (s$^{-1}$) is the collisional power loss per electron divided by its mean thermal energy at 3~eV.

\subsection{Analytical afterglow transport}\label{sec:abdark}
After switch-off, AB uses a spatially uniform electron thermal voltage $T_e(\tau)$, where $\tau=t-t_L$. To close the energy balance, it represents the plasma as a slab of length $L=20$~mm with two equal loss areas. Each end loses electrons at the ambipolar particle flux $n_e c_s$, with $c_s=\sqrt{eT_e/m_2}$ for molecular-ion mass $m_2$. An escaping electron removes $A_w eT_e$ in excess of the mean energy $3eT_e/2$ already accounted for by the decrease in particle number. For a floating Maxwellian plasma, $A_w=[1+\ln(m_2/(2\pi m_e))]/2$. The area-to-volume ratio $2/L$ then gives the cooling rate per remaining electron,
\[
 \frac{3}{2}\frac{dT_e}{d\tau}=-\frac{2}{L}\,c_s A_wT_e .
\]
Since $c_s\propto\sqrt{T_e}$, integration from $T_0=3$~V gives $\sqrt{T_0/T_e}=1+\tau/t_h$, with $t_h=3L/(2A_wc_{s0})=679.178$~ns and $c_{s0}=\sqrt{eT_0/m_2}=11.985$~km\,s$^{-1}$. The two loss areas set the energy-loss rate. In the particle calculation ions can cross $z=L$ in either direction.

The ambipolar pressure gradient drives ion motion. Drag damps the velocity imparted at time $s$ as $e^{-\nu_m(\tau-s)}$. Integrating that velocity in time gives the factor $1-e^{-\nu_m(\tau-s)}$ in the diffusion clock $H$ of Eq.~\eqref{eq:heatclock}, with $D=dH/d\tau$. AB evaluates the drag for a reference mixture after complete molecular conversion. The direct proton fraction is $f_p=(\sigma_p+2\sigma_{pp})/(\sigma_2+\sigma_p+2\sigma_{pp})$, with $f_3=1-f_p$ and $f_2=0$. The mass and drag per ion give
\[
 \bar m_i=\sum_s f_sm_s,\qquad
 \mu=\frac{e}{\sum_s f_s m_s\nu_{m,s}},\qquad
 \nu_m=\frac{e}{\bar m_i\mu}.
\]
Here $\nu_{m,s}$ is each species' momentum-transfer frequency in 300-K hydrogen.

\begin{figure}[tb]
\centering
\includegraphics[width=.98\columnwidth]{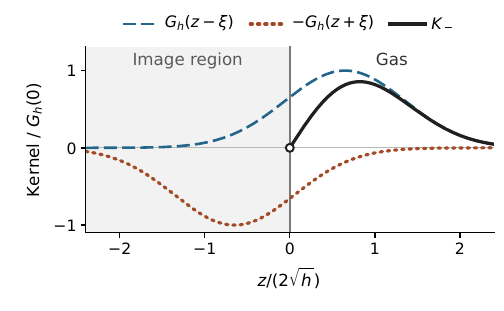}
\caption{\label{fig:afterglow-images}Absorbing-wall image construction for a source at $\xi/(2\sqrt h)=0.65$. Subtracting the image at $-\xi$ from the Gaussian centered at $\xi$ gives the density kernel $K_-$ in the gas. The curves are normalized by $G_h(0)$.}
\end{figure}

For a packet spreading from height $\xi$, the Gaussian and its image about the mask give
\begin{align}
 G_h(r)&=e^{-r^2/(4h)}/\sqrt{4\pi h},\nonumber\\
 K_\pm(h;z,\xi)&=G_h(z-\xi)\pm G_h(z+\xi).
 \label{eq:images}
\end{align}
Here $h$ is the accumulated diffusivity (m$^2$). Figure~\ref{fig:afterglow-images} shows why an absorbing mask can have both zero density and a finite inward flux. At $z=0$ the two contributions to $K_-$ cancel, but their derivatives add. The even kernel $K_+$ propagates the initially directed flux.

Lateral spreading also changes the fraction of the beam sampled by the strip of width $W$. Integrating the displaced Gaussian over the strip and dividing by its initial integral gives
\begin{equation}
 X(h,d)=\frac{\sum_{\pm}\operatorname{erf}[(W/2\pm d)/\sqrt{b^2+4h}]}
 {2\operatorname{erf}[W/(2b)]},
 \label{eq:spread}
\end{equation}
where $b$ is the initial beam radius and $d$ its lateral displacement. Let $\mathcal A_h f=X(h,0)\int_0^\infty K_-(h;z,\xi)f(\xi)\,d\xi$, with $\mathcal A_0 f=f$. The reaction matrix $C(s)$ retains a fraction $e^{-\nu s}$ of the $\mathrm H_2^+$, transfers the rest to $\mathrm H_3^+$ and leaves protons unchanged. For the molecular-origin and impact-born populations, transport of the switch-off density $\mathbf n_L^b$ and integration of the subsequent sources give
\begin{align}
 \mathbf n^b={}&C(\tau)\mathcal A_{H(\tau)}\mathbf n_L^b\nonumber\\
 &+\int_0^\tau\!\mathcal A_{\Delta H}\!
 \left[C(\tau-s)\mathbf S_{\rm rem}(s)
 +e^{-\nu_m s}C(\tau)\mathbf d_L\right]ds ,
 \label{eq:abmol}
\end{align}
where $\Delta H=H(\tau)-H(s)$. The first source $\mathbf S_{\rm rem}$ is the residual first-collision rate per unit cross section from Sec.~\ref{sec:switchoff}, multiplied by $\sigma_2(b_p,b_2,0)^\mathsf T$. The other source retains the convergence $\mathbf d_L=-\partial_z\mathbf J_L^b$ of the initial flux. The associated flux is $\boldsymbol\Gamma^b=e^{-\nu_m\tau}C(\tau)\mathbf J_L^b-D\partial_z\mathbf n^b$.

Direct recoil protons follow a different history. Holding their drag $\gamma$ at its birth value gives displacement $\mathbf v a_d$ with $a_d=(1-e^{-\gamma\tau})/\gamma$. The charge-exchange frequency $c_x(s)$ is evaluated at the slowed energy $E_0e^{-2\gamma s}$ for birth energy $E_0$. A proton either survives, exchanges charge to form $\mathrm H_2^+$, or also converts to $\mathrm H_3^+$. Their respective probabilities are
\begin{align}
 p_p&=\exp[-\textstyle\int_0^\tau c_x(s)ds],\nonumber\\
 p_2&=\int_0^\tau c_x(s)p_p(s)e^{-\nu(\tau-s)}ds,\quad
 p_3=1-p_p-p_2 .
 \label{eq:cxtags}
\end{align}
Multiplying the recoil inventory at switch-off by $p_j$ gives the contribution $F_j$ in Eq.~\eqref{eq:aball}. Molecular products inherit the displaced parent packet, which spreads with $h=H(\tau)$ and strip factor $X_v=X(h,v_xa_d)$. Applying the directed displacement before diffusion at the absorbing plane is an approximation. It permits finite wall flux as the density tends to zero, so the predicted proton drift $\Gamma_p/n_p$ can diverge there.

\subsection{Charge reversal and coupled negative sheath}
When emission stops, electrons still arriving at the mask reduce its positive charge. The surface charge first vanishes at delay $\tau_r$. TS advances the ion trajectories in a prescribed field until the proton response time $\tau_i$. Thereafter the ion density enters Poisson's equation and the ion flux to the mask enters the surface-charge balance [Eq.~\eqref{eq:feedback}]. The updated field changes the ion trajectories and the barrier that electrons must cross to escape. Electron losses in turn change both the surface charge and the energy of the remaining electrons. TS repeats the trajectory and field calculations to obtain a consistent field history.

During reversal, tracing electrons back to the mask identifies the outgoing and returning populations missing after switch-off. For $\tau_r<\tau<\tau_i$, TS estimates the field with the ion density frozen at $N_{\rm bg}$ (m$^{-3}$). Integrating a Maxwellian electron distribution over the accessible normal velocities at the local potential gives
\begin{resultformula}
\begin{equation}
 \frac{n_e}{N_{\rm bg}}=
 e^{-\psi}\frac{1+\operatorname{erf}\sqrt{B-\psi}}
 {1+\operatorname{erf}\sqrt B},\qquad 0\leq\psi\leq B .
 \label{eq:mat}
\end{equation}
\end{resultformula}
Here $\psi$ and $B$ are the local potential drop and wall barrier in units of the frozen-ion thermal voltage. The two short-delay near-wall trajectory calculations are described in Sec.~\ref{sec:switchoff}.

Once the ions feed back on the field, TS follows the directed survivors and assigns scattered ions to a population undergoing ambipolar spreading. Near the wall, a finite inward flux replenishes the molecular population. TS assumes that its weight in Eq.~\eqref{eq:ionmix} is the product
\begin{equation}
 \omega_s=
 \left[1-\exp\!\left(-\int_{\tau_r}^\tau\!\frac{G_w^0}{N_{<z}}ds\right)\right]
 \frac{2\Delta V}{T_b+T_i+2\Delta V}.
 \label{eq:turnover}
\end{equation}
The first factor is the fraction replenished at a reference wall supply $G_w^0$ (m$^{-2}$\,s$^{-1}$) from an areal inventory $N_{<z}$ (m$^{-2}$). The second measures the local sheath energy gain $e\Delta V$ relative to that gain plus the thermal scale $e(T_b+T_i)/2$. The drop $\Delta V$ is measured from the sheath entrance at three local Debye lengths. The weight vanishes for protons and outside this layer. Conservation of the species inventory integrated over the column fixes the separate normalization $\alpha_s$. The three-Debye-length matching height and the turnover weight specify a near-wall closure. The normalization fixes one column integral per species. A local continuity test would additionally compare each layer's inventory change with its reactions and boundary fluxes.

The electron spectrum initially contains both gas-born and wall-emitted electrons. Collisions, escape and transverse spreading deplete these populations during the afterglow. The wall barrier selects which directions are occupied at each electron energy $x$ (in units of $eA$). Integrating over the allowed direction cosines from $-1$ to $\mu_c$ gives the number and flux weights $a_0=(1+\mu_c)/2$ and $a_1=(\mu_c^2-1)/4$. With the spectral weight $R_x$ and normalization $\mathcal N$ of Eq.~\eqref{eq:spectrum},
\begin{resultformula}
\begin{align}
 U(\psi)&=\mathcal N^{-1}\int_0^\infty R_x\sqrt{x}\,a_1dx,\nonumber\\
 \mathcal G(\psi)&=\tfrac23\left[\mathcal N^{-1}
             \int_0^\infty R_x x a_0dx-U^2\right],\nonumber\\
 G_e&=-n_{\rm ref}\sqrt{2eA/m_e}\,U(0).
 \label{eq:angularT}
\end{align}
\end{resultformula}
Subtracting the drift term $U^2$ gives the thermal moment and hence $T_e=A\mathcal G$. The electron number flux lost to the wall, $G_e$ (m$^{-2}$\,s$^{-1}$), enters both the wall-charge and reservoir-energy balances. The net electron drift in the gas follows separately from total-current balance in Eq.~\eqref{eq:feedback}. The reservoir cools according to
\begin{align}
 \tfrac32\dot T={}&-P_g-
 \frac{(\bar E_{\rm hit}-3T/2)G_e}{n_{\rm ref}L}\nonumber\\
 &-T\left[\nu_{\rm side}+\frac{c_s}
 {L_{\rm exp}+\int_0^\tau c_s(s)\,ds}\right].
 \label{eq:energy}
\end{align}
Here $P_g$ is the collisional energy loss per electron divided by $e$ (V\,s$^{-1}$). Escape cools the reservoir when the mean energy of the lost electrons, $e\bar E_{\rm hit}$, exceeds $3eT/2$. The last term accounts for transverse expansion at rate $\nu_{\rm side}$ and axial expansion at ion sound speed $c_s=[e(T+T_i)/\bar m_i]^{1/2}$ from an initial length $L_{\rm exp}=40$ mm. TS represents these losses with one reservoir temperature $T$.

Particles can cross $z=L$ in either direction. The finite length $L$ in the loss term and the outer condition $E_z(L)=0$ are additional model assumptions. The grounded upper wall in PIC therefore limits the interpretation of differences near that boundary.

Across the 248 field updates after feedback begins, the largest discrete Gauss-law residual is $1.3\times10^{-9}$ when expressed relative to $en_{\rm ref}/\epsilon_0$, where $n_{\rm ref}$ is the instantaneous reference density. The largest wall-current imbalance is $6.0\times10^{-8}$ of the incident ion current.

\section{Conclusions}\label{sec:conclusions}

We developed a one-dimensional model of the hydrogen plasma above a floating, photoemitting mask during the first EUV pulse and its afterglow. Ion densities and directed fluxes at switch-off connect the two stages. A three-dimensional PIC calculation tests the analytical baseline and its semi-analytical extension against both profiles in the gas and ion arrivals at the mask.

The clearest result concerns the positive-ion density peak at switch-off. PIC and the extension both place the peak near the mask, with $\mathrm{H}_2^+$ moving away from the surface at that height. In the model, the outward sheath field is stronger closer to the mask, so trailing ions gain on those ahead. Following ions in a field held fixed within each flight segment already produces the peak. Resolving the field evolution within each segment shifts the peak toward the PIC maximum. In the illuminated bulk, ion production, conversion, and transport at the birth velocities already give a useful estimate of total ion buildup. The surface flux is a more demanding prediction. During the first 50~ns after switch-off the extension overestimates the total number of ions reaching the central mask by nearly a factor of two, principally through the molecular ions.

For electrons, keeping separate energy moments for the faster gas-born and slower mask-emitted populations captures much of the temperature rise away from the illuminated mask. The improvement persists when each height interval is weighted by its thickness. The illuminated ion-driving field and the electron density come from separate sheath approximations. Their potential and net charge therefore have limited accuracy when used together. Computing the outgoing and returning electron currents in the same potential that accelerates the ions would directly test the effect of this approximation.

A pulse-train calculation would pass the residual particle populations and mask charge into the next pulse. The present model retains too many ions late in the afterglow. Matching both the upper boundary and the extent of the optical source to those of the PIC calculation would help locate the missing loss. A subsequent model resolving the mask normal and the short axis of the light spot could test how far the central-column result extends toward the beam edge, where lateral transport can change the particle balance.

\begin{acknowledgments}
The authors used OpenAI Codex (including \texttt{gpt-6.2-astra} during model development) to assist with mathematical derivations, to write code for evaluating the model and plotting its predictions alongside the PIC data, and to refine the English text. The authors take full responsibility for the content of this article.
\end{acknowledgments}
\section*{Author declarations}
\subsection*{Conflict of interest}
The authors have no conflicts to disclose.

\subsection*{Author contributions}
\textbf{Yinjian Zhao:} Conceptualization, methodology, software, investigation, formal analysis, data curation, validation, visualization, writing -- original draft, and writing -- review and editing.
\textbf{Zhe Liu:} Software (PIC code), investigation (PIC simulations), visualization (PIC figures), and writing -- review and editing.

\section*{Data availability}
The data that support the findings of this study are available from the corresponding author upon reasonable request.
\bibliography{references}
\end{document}